\documentclass[
 aps,
 prl,
 reprint,superscriptaddress,nofootinbib,
 amsmath,amssymb,
]{revtex4-2}

\usepackage{graphicx}
\usepackage{dcolumn}
\usepackage{bm}
\usepackage{enumitem}
\usepackage{overpic} 
\begin{document}

\title{Equilibrium complex crystals from strongly polydisperse hard spheres}

\author{Lotte Meilof}
\email[Contact author: ]{l.meilof@uu.nl}
\affiliation{Soft Condensed Matter and Biophysics, Debye Institute for Nanomaterials Science, Utrecht University, Utrecht, Netherlands}

\author{Laura Filion}
\affiliation{Soft Condensed Matter and Biophysics, Debye Institute for Nanomaterials Science, Utrecht University, Utrecht, Netherlands}

\author{Frank Smallenburg}
\affiliation{Universit\'e Paris-Saclay, CNRS, Laboratoire de Physique des Solides, 91405 Orsay, France}

\date{\today}

\begin{abstract}
Polydispersity, such as a variation in particle size, is inevitable in colloidal experiments, but often ignored in simulations. In this Letter, we explicitly study the effect of polydispersity on the freezing of hard-sphere fluids with a Gaussian size distribution. To this end, we perform direct-coexistence simulations in the semigrand-canonical ensemble to determine the freezing lines for six multicomponent crystals. By comparing the resulting single-crystal freezing lines, we show that, at low fluid polydispersities, the FCC crystal is most stable, while at higher polydispersities the multicomponent crystals MgZn$_2$ and ico-NaZn$_{13}$ are the stable phases. Within each crystal, the particles' equilibrium size distributions are influenced by their local environment, resulting in multimodal particle size distributions. Beyond moderate polydispersity, the equilibrium crystal of hard spheres is therefore not FCC, but rather a complex size-ordered crystal phase.

\end{abstract}
\maketitle

When studying colloidal self-assembly, polydispersity is generally considered to be a nuisance: it frustrates and slows down the formation of ordered crystals. For hard spheres, the effect of polydispersity on the formation of face-centered cubic (FCC) crystals has been extensively explored \cite{barrat1986stability, pusey1987effect, bolhuis1996monte, phan1998effects,bartlett1999reentrant, kurita2012measuring, fasolo2003equilibrium, fasolo2004fractionation, kofke1999freezing, sollich2010crystalline, wilding2010phase, bolhuis1996numerical, castagnede2025freezing, de2025local}. Specifically, above a polydispersity of around 10\% ~\cite{barrat1986stability,pusey1987effect,phan1998effects,bartlett1999reentrant}, spontaneous crystallization into an FCC phase typically becomes infeasible both in computer simulations and colloidal experiments. As a result, polydisperse hard spheres have become a staple for studying the glass transition (e.g. Refs. \cite{zaccarelli2015polydispersity, brambilla2009probing, tanaka2010critical, ninarello2017models}). It is often assumed that these systems have no accessible crystal phase at all.

This picture, however, neglects the possibility of other crystal phases. In polydisperse systems, two coexisting phases can have different size distributions, a phenomenon known as fractionation \cite{fasolo2004fractionation}. As a result, a hard-sphere fluid with a unimodal distribution could (partially) freeze into a crystal with a more complex distribution of sizes. Recent simulations of polydisperse hard spheres, using swap algorithms to accelerate dynamics, show the spontaneous formation of complex crystals, including Laves phases (typically associated with binary sphere mixtures) \cite{bommineni2019complex, lindquist2018communication, coslovich2018local}, and a highly complex Frank-Kasper phase called oS276 \cite{bommineni2019complex}. This clearly suggests that the FCC-only picture for the freezing of polydisperse hard spheres is insufficient. However, significant open questions remain. Are these phases thermodynamically stable, or do they result from kinetic effects? And at what polydispersity does a non-FCC crystal take over as the most stable crystal phase at the freezing point?

Answering these questions requires locating fluid-crystal coexistences, accounting for fractionation, for multiple candidate crystal structures and over a broad range of polydispersity. Standard free-energy routes, as have been used in the past for the FCC freezing line (e.g. Refs. \cite{fasolo2003equilibrium, fasolo2004fractionation, kofke1999freezing, sollich2010crystalline, wilding2010phase, bolhuis1996numerical}) become impractical here. Recently, we combined semigrand-canonical simulations \cite{wilding2010phase,bolhuis1996monte, bolhuis1996numerical, kofke1987nearly} with direct coexistence \cite{smallenburg2024simple} to map out the FCC freezing line for a Gaussian hard-sphere mixture up to 14\% polydispersity \cite{castagnede2025freezing}. Here, we extend this approach to determine the freezing line of the same mixture up to a polydispersity of 30\%, taking into account seven candidate crystal phases. We find that the stable crystal changes from FCC to the MgZn$_2$ Laves phase at a polydispersity of 12\%, and then to ico-NaZn$_{13}$ at 23\%. Within these crystals, different sublattices correspond to different size populations, leading to multimodal size distributions within the crystal phase. Our results show that complex non-FCC phases are an inherent part of the equilibrium freezing line of polydisperse hard spheres.

As our model, we consider hard spheres with a Gaussian size distribution. Specifically, the distribution of the particle diameter $\sigma$ in the fluid phase is given by 
\begin{equation}
\mathcal{P}_f(\sigma)=\frac{1}{p \bar{\sigma}_f \sqrt{2 \pi}} \exp \left(-\frac{1}{2}\left(\frac{\sigma-\bar{\sigma}_f}{p \bar{\sigma}_f}\right)^2\right),
\label{eq:distributionGaussian}
\end{equation}
where $p$ is the polydispersity of the fluid and $\bar{\sigma}_f$ is the mean particle diameter in the fluid. Our aim is to map out the freezing line of this system, i.e. the points in parameter space where the fluid becomes metastable with respect to (partial) crystallization. Note that the size distribution in the crystal phase $\mathcal{P}_\chi(\sigma)$ is not necessarily Gaussian or otherwise restrained. Instead, the crystal size distribution along the freezing line is imposed by the conditions of thermodynamic equilibrium.

\begin{figure}
\centering
\begin{tabular}{ccc}
    a) $\mathrm{MgCu_2}$ &
    b) $\mathrm{MgZn_2}$ &
    c) $\mathrm{MgNi_2}$ \\[2pt]
    
    \includegraphics[width=0.32\linewidth]{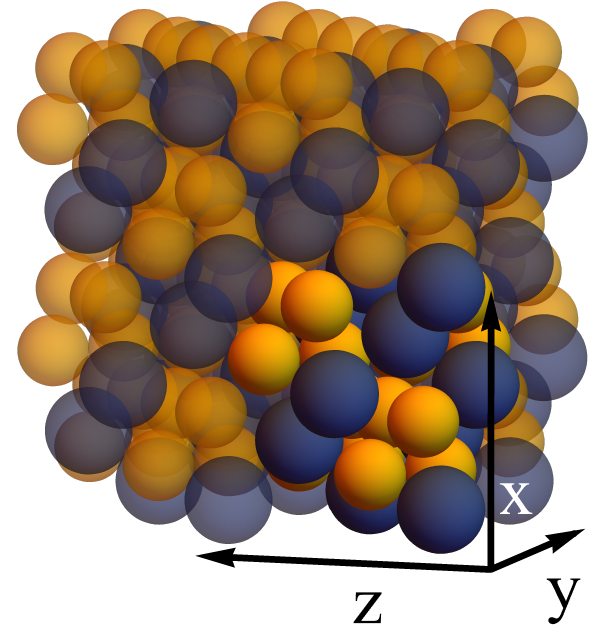} &
    \includegraphics[width=0.30\linewidth]{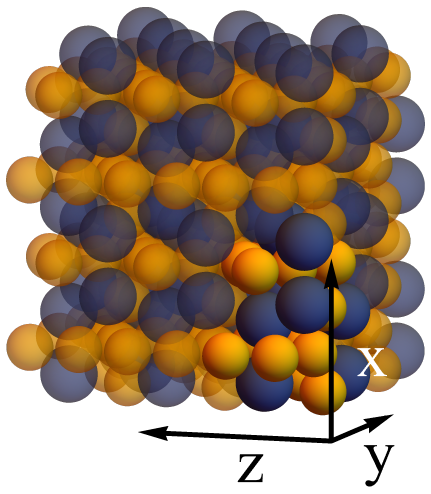} &
    \includegraphics[width=0.33\linewidth]{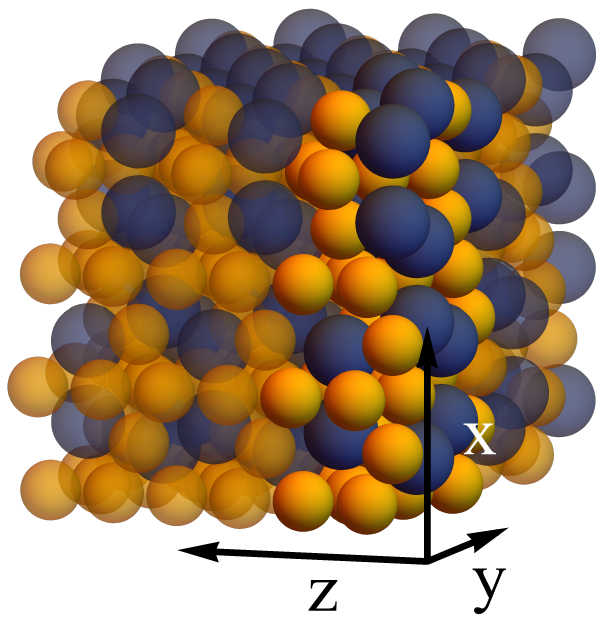} \\[5pt]
    
    d) $\mathrm{AlB_2}$ &
    e) $\mathrm{ico\text{-}NaZn_{13}}$ &
    f) $\mathrm{oS276}$ \\[2pt]
    
    \includegraphics[width=0.28\linewidth]{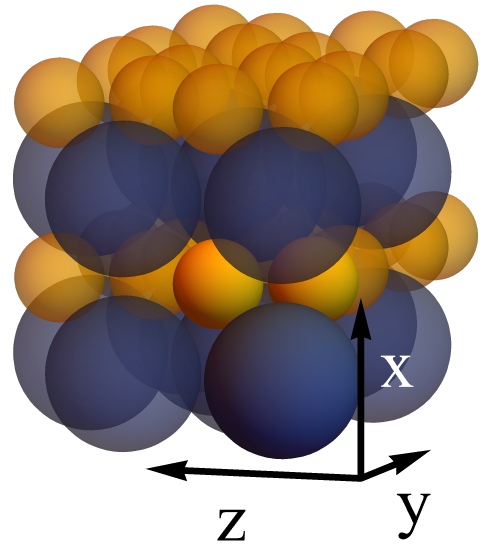} &
    \includegraphics[width=0.31\linewidth]{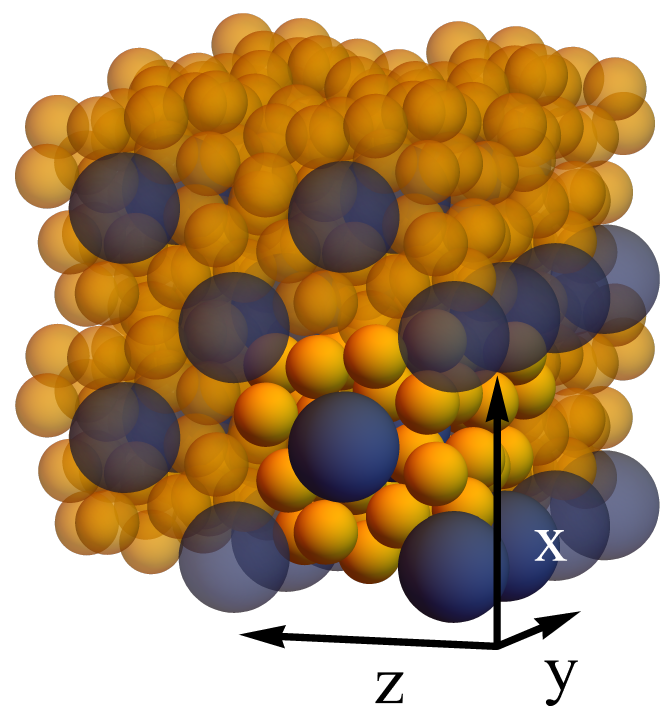} &
    \includegraphics[width=0.34\linewidth]{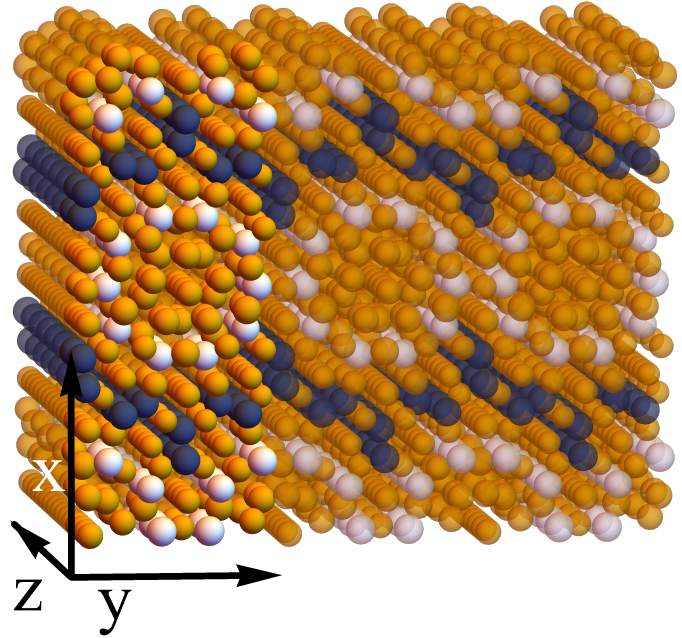} \\
\end{tabular}
\vspace{-0.25cm}
\caption{
The candidate crystals, with one unit cell shown as fully opaque in each structure. a-c) The Laves phases $\mathrm{MgCu_2}$, $\mathrm{MgZn_2}$, and $\mathrm{MgNi_2}$, d) $\mathrm{AlB_2}$, e) $\mathrm{ico\text{-}NaZn_{13}}$, and f) oS276. The phases in (a-e) are colored based on particle type using the conventional binary description with yellow for small particles and blue for large particles. The oS276 phase in panel (f) has no predefined types or sizes, instead particles are colored by the number of Frank-Kasper bonds they form \cite{frank1958complex, pedersen2010geometry}. Yellow, white and blue particles have 0, 1 and 4 Frank-Kasper bond(s) respectively.
The crystals are shown in the orientation used in the long-box direct-coexistence simulations.
}
\label{fig:structures}
\vspace{-0.5cm}
\end{figure}

To select candidate crystal structures for our direct-coexistence simulations, we draw inspiration from past studies exploring the spontaneous self-assembly of polydisperse mixtures \cite{bommineni2019complex, coslovich2018local, lindquist2018communication, cabane2016hiding}, and from the well-known phase behavior of bidisperse hard spheres \cite{eldridge1993entropy, filion2009prediction, hynninen2009stability, alkemade2026determining, schofield2005stability, bartlett1992superlattice, hunt2000superlattice, bartlett1993freezing, bartlett1990freezing}. 
Based on this, the non-FCC candidate crystals we consider are the three Laves phases ($\mathrm{MgCu_2}$, $\mathrm{MgZn_2}$ and $\mathrm{MgNi_2}$), the $\mathrm{AlB_2}$ phase, the $\mathrm{ico\text{-}NaZn_{13}}$ phase and the oS276 phase. The oS276 phase, with a unit cell of 276 particles, was discovered only recently in self-assembly simulations of a polydisperse system \cite{bommineni2019complex} and has no known atomic counterpart. All candidate crystals are shown in Fig. \ref{fig:structures}. In addition to these phases, we also explored the possibility of the NaCl and LS$_6$ crystal phases found in binary hard spheres around size ratio 0.3 \cite{filion2011self, trizac1997stability}, but found that we could not stabilize them at reasonable pressures.

\begin{figure}
\centering
\begin{tabular}{ccc}
    \includegraphics[width=0.95\linewidth]{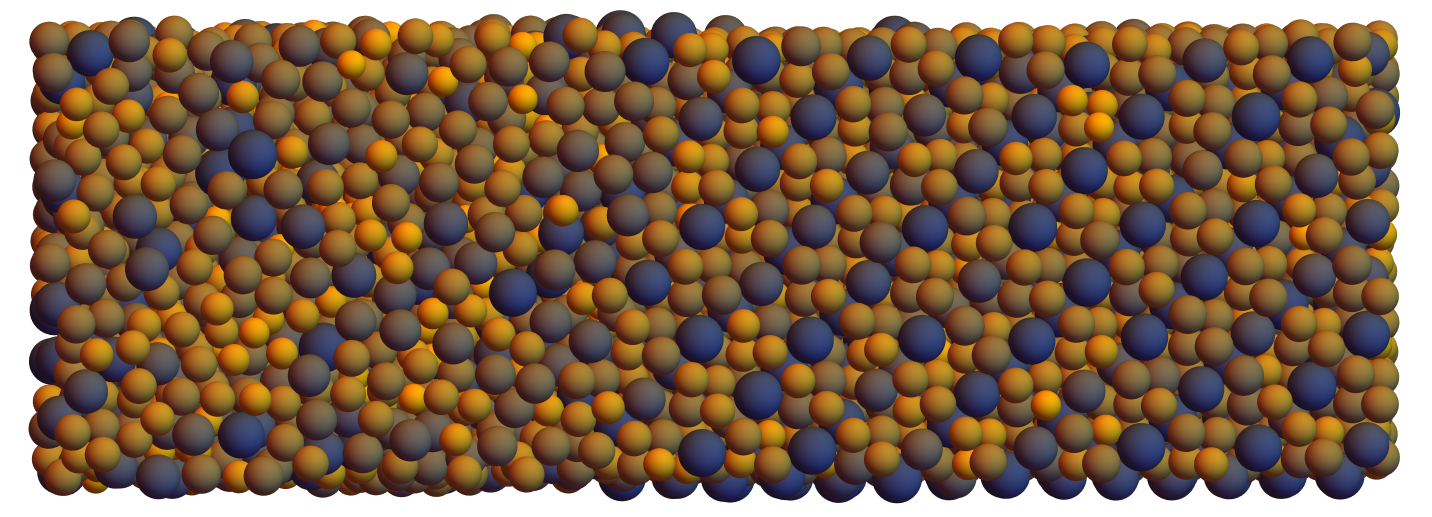} \\[5pt]
    \includegraphics[width=0.9\linewidth]{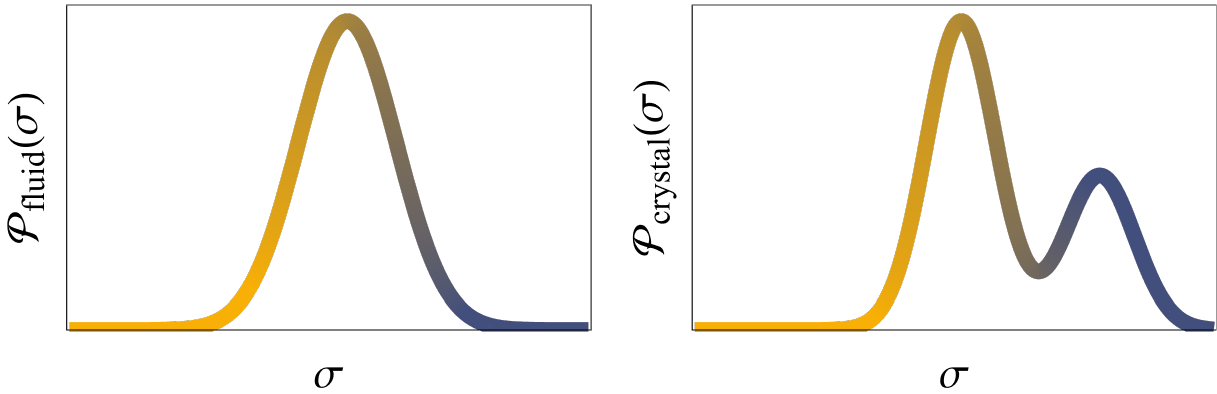}
\end{tabular}
\vspace{-0.25cm}
\caption{(top) A typical snapshot of a long-box direct-coexistence simulation, with particles colored according to their diameter $\sigma$. The left part of the box is the polydisperse fluid and the right part of the box is the polydisperse MgCu$_2$ crystal. (bottom) A schematic plot of the particle size distribution $\mathcal{P}(\sigma)$ in both phases shows that while the fluid has a single Gaussian peak, the size distribution of the crystal is bimodal.
}
\label{fig:longbox}
\vspace{-0.5cm}
\end{figure}

To study our system, we make use of simulations in both the canonical and semigrand-canonical ensemble. The canonical ensemble simulations, applied only to the fluid phase, are performed using event-driven molecular dynamics (EDMD) \cite{smallenburg2022efficient} at fixed number of particles $N$, volume $V$, and temperature $T$, and with a fixed Gaussian size distribution. The semigrand-canonical simulations are performed using event-driven Monte Carlo (EDMC) simulations \cite{peters2012rejection, castagnede2024fast} where the particles are allowed to change size during the simulation. These size changes are stochastically controlled based on an imposed relative chemical potential function $\delta\mu(\sigma) = \mu(\sigma) -\mu(\sigma_\mathrm{ref})$, defined with respect to an arbitrary reference particle diameter $\sigma_\mathrm{ref}$.

We follow the method of Ref. \cite{castagnede2025freezing}, which aims to find, for a given fluid polydispersity, a pair of fluid and crystal state points which have equal temperatures, pressures, and chemical potentials. Note that since we are working with polydisperse mixtures, the chemical potential $\mu(\sigma)$ is a function of the particle size. For a given polydispersity $p$ and candidate crystal structure, the method can be summarized in three steps:
\begin{enumerate}[leftmargin=*]
    \item For a range of trial fluid densities $\rho_f$, we use event-driven molecular dynamics (EDMD) simulations in the canonical ensemble to measure their pressure $P_f$ and calculate their relative chemical potential $\delta\mu(\sigma)$. In particular, we measure the forces on the surface of each particle, and then integrate these forces to obtain $\delta\mu(\sigma)$ \cite{castagnede2025freezing}. We have confirmed that imposing $\delta \mu(\sigma)$ in semigrand-canonical simulations of the fluid phase recovers the original Gaussian size distribution.
    \item For each trial fluid, we then find a trial crystal state point that has the same pressure and $\delta \mu(\sigma)$ as the trial fluid. To do this, we perform simulations in the semigrand-canonical ensemble. In particular, we simulate the crystal at different densities and with different simulation box shapes to locate a state point where the crystal is both unstrained (i.e. the pressure tensor is isotropic), and its overall pressure equals $P_f$.
    \item Finally, we perform a direct-coexistence simulation in the semigrand-canonical ensemble for each pair of trial fluid and trial crystal. In these simulations, the two phases are placed in contact in a simulation box that is elongated in the $z$-direction as shown in Fig. \ref{fig:longbox}. During each simulation, we measure the pressure along the $z$-axis. We then plot the measured pressures as a function of the trial fluid density and find the point where this curve intersects $P_f$. This intersection point marks the equilibrium coexistence \cite{castagnede2025freezing}.
\end{enumerate}

An example of this analysis for the MgZn$_2$ Laves phase at polydispersity 0.16 is shown in the Supplemental Material (SM) \cite{SM}. Repeating the process at different fluid polydispersities for each candidate crystal results in the freezing lines shown in Fig. \ref{fig:freezingline}a. Depending on the fluid polydispersity, we observe multiple (meta)stable fluid-crystal coexistences at different pressures. In practice, the equilibrium freezing line is determined by the lowest pressure at which the fluid can coexist with a crystal. Hence, at each fluid polydispersity $p$, the candidate crystal with the lowest coexistence pressure is the one that contributes to the freezing line. We conclude that, as expected, at low polydispersities the FCC crystal is most stable. From around $p \simeq 0.12$ to $p \simeq 0.23$, the Laves phase $\mathrm{MgZn_2}$ is the most stable. Finally, for even higher polydispersities around $p \gtrsim 0.23$ up to the largest investigated polydispersity ($p = 0.3$), the $\mathrm{ico\text{-}NaZn_{13}}$ crystal is the most stable crystal phase at freezing. 

For all investigated fluid polydispersities, the three Laves phases (MgZn$_2$, MgNi$_2$, and MgCu$_2$) have extremely similar coexistence pressures, indicating that these three phases are very close in free energy. This is consistent with past observations in binary hard spheres, where the free-energy difference between the three Laves phases was found to be on the order of $0.002 k_B T$ per particle at the freezing line \cite{hynninen2009stability}. Notably, the most stable phase for both our polydisperse mixture and for binary hard spheres is the MgZn$_2$ phase. 

In contrast, the AlB$_2$ phase, which is stable in binary hard-sphere mixtures around size ratios 0.5 to 0.62 \cite{eldridge1995binary, eldridge1993entropy} does not appear as a stable phase in our phase diagram. Similarly, the oS276 is also not stable at freezing, despite its observation in the spontaneous self-assembly simulations by Bommineni \textit{et al.} \cite{bommineni2019complex}. This absence may have several explanations. It may indicate that the oS276 phase is more easily accessible kinetically than the more stable Laves or FCC phase at freezing. Alternatively, it is possible that the oS276 phase appears in the phase diagram at densities beyond the freezing line, which our method does not allow us to probe. 

In Fig. \ref{fig:freezingline}b, we replot the freezing line in the number density-polydispersity representation. Here, the solid symbols represent the fluid cloud curve: the density of the fluid phase at freezing. The open symbols denote the corresponding crystal shadow curve: the density of the crystal that coexists with the fluid at freezing. Note that in a polydisperse system, this latter curve in general does not coincide with the melting line \cite{sollich2002predicting}. Similar to what was observed for the FCC phase in earlier studies \cite{fasolo2004fractionation, fasolo2003equilibrium, bolhuis1996monte, castagnede2025freezing}, we see that at high polydispersities, the number density of all crystal phases is lower than that of the fluid phase. This is the result of the fact that polydisperse crystals tend to select the larger particles out of the overall size distribution, leading to an overall lower crystal number density. One drawback of our method is that the direct coexistence simulations do not perform well when the fluid and crystal number densities are extremely close together. Specifically, without a sufficient density gap between the two phases, the fluctuations in the amount of crystal present in the long-box simulations become very large, inevitably leading to a system that is either fully crystalline or fluid. This is the reason that the lower points of the oS276 line in Fig. \ref{fig:freezingline}a are dashed: for those points, we could not accurately pinpoint the freezing line, and instead estimated it based on the density at which the system switches from fully melting to fully freezing.

Replotting the freezing line in terms of the packing fraction instead (as shown in Fig. \ref{fig:freezingline}c) shows that the packing fraction of the crystal phases is still always higher than in the fluid phase. Note that, as with the pressure diagram, the left-hand envelope of the fluid packing fraction lines again denotes the equilibrium freezing line of the system.

\newcommand{\plabel}[1]{{\small #1}}

\begin{figure*}
    \centering
    \begin{overpic}[width=1.0\linewidth]{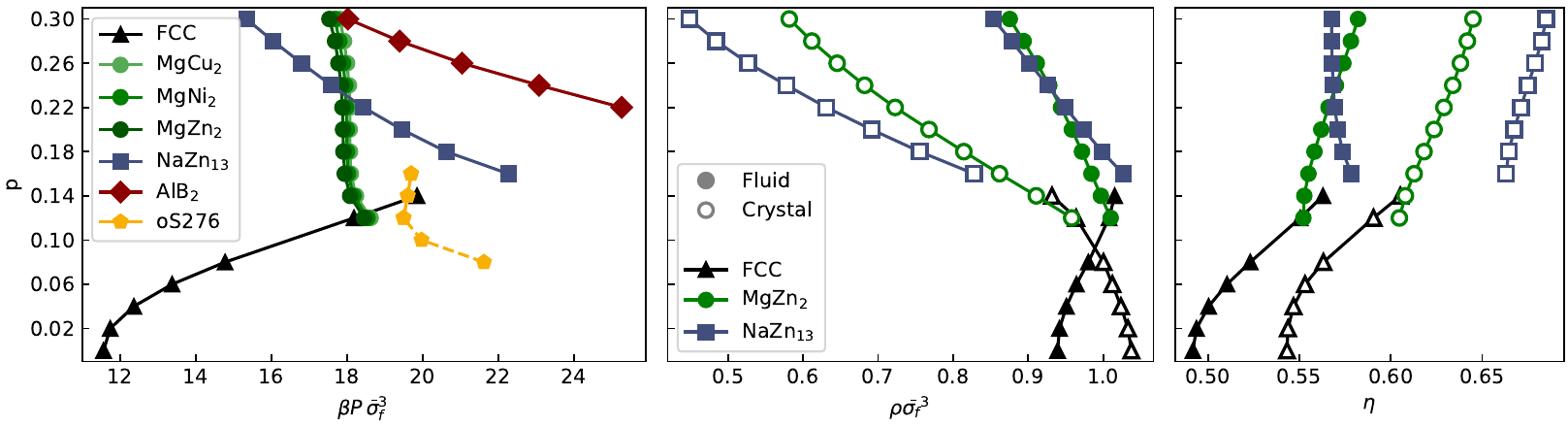}
        \put(0,  27.7){\plabel{a)}}
        \put(42.4, 27.7){\plabel{b)}}
        \put(75, 27.7){\plabel{c)}}
    \end{overpic}

    \vspace{0.5cm}

    \begin{tabular}{cccc}
    \begin{overpic}[height=0.188\linewidth]{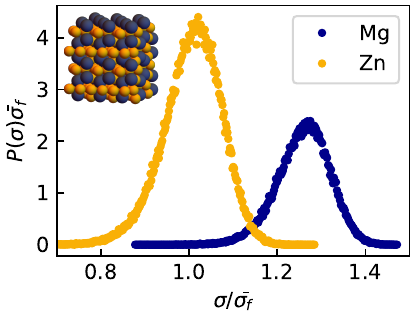}
        \put(0,79){\plabel{d)}}
    \end{overpic} &
    \begin{overpic}[height=0.188\linewidth]{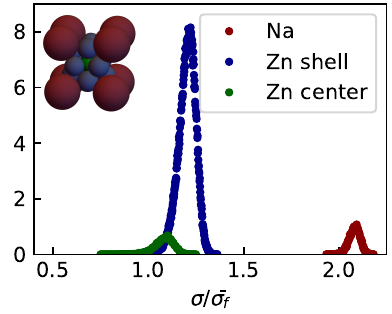}
        \put(3,83){\plabel{e)}}
    \end{overpic} &
    \begin{overpic}[height=0.188\linewidth]{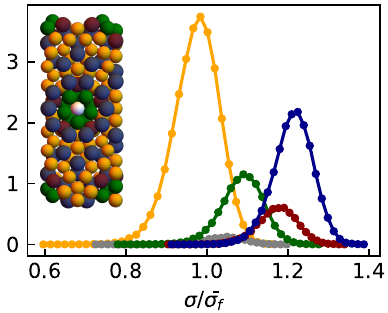}
        \put(3,84){\plabel{f)}}
    \end{overpic} &
    \begin{overpic}[height=0.188\linewidth]{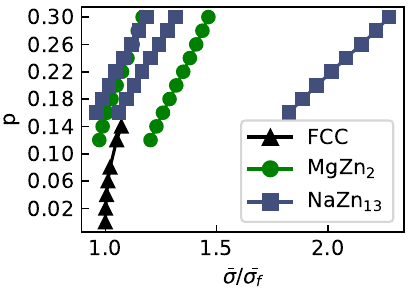}
        \put(3,73){\plabel{g)}}
    \end{overpic}
    \end{tabular}
    \vspace{-0.5cm}
    \caption{
    a-c) The single-crystal freezing lines for all candidate crystals. The data for the FCC freezing line is taken from Ref.~\cite{castagnede2025freezing}. The dashed part of the oS276 freezing line indicates a lower accuracy. The lines are only drawn as a guide to the eye. The thermodynamically stable crystal changes from FCC to $\mathrm{MgZn_2}$ to $\mathrm{ico\text{-}NaZn_{13}}$, as fluid polydispersity is increased. The freezing line is plotted in terms of pressure (a), number density (b) and packing fraction (c).
d-f) The particle size distributions of the coexisting crystals along the freezing line, with particles grouped based on their lattice site in the crystal. d) MgZn$_2$ at polydispersity $p = 0.16$, e) ico-NaZn$_{13}$ at polydispersity $p = 0.24$, and f) oS276 at polydispersity $p = 0.14$. For each crystal, the color in the size distribution graph corresponds to the color in the drawn structure.
g) The mean particle size for each type separately in the FCC phase (one type), MgZn$_2$ phase (two types) and ico-NaZn$_{13}$ phase (three types), as a function of polydispersity $p$. The data for the FCC mean size is taken from Ref.~\cite{castagnede2025freezing}.}
    \label{fig:freezingline}
    \vspace{-0.5cm}
\end{figure*}

Next, we turn our attention to the equilibrium size distribution in the coexisting crystals. To determine the size distribution, we simulate each crystal (without coexisting fluid) in the semigrand-canonical ensemble under coexistence conditions. In this ensemble, the particle size distribution can equilibrate freely, and we can sample over many realizations of the distributions during one simulation. The results are shown in Fig. \ref{fig:freezingline}d-f, where we split out the size distribution into multiple curves each associated with specific lattice sites in the crystal. Specifically, in Fig. \ref{fig:freezingline}d, we show distributions of sizes in the MgZn$_{2}$ crystal at the Mg and the Zn lattice positions separately. We observe that the particle sizes are spread around two mean values with the characteristic Laves phase size ratio of $\bar\sigma_{\mathrm{Zn}}/\bar\sigma_{\mathrm{Mg}} \simeq 0.8$, consistent with the size ratio regime where binary hard spheres have a stable Laves phase (0.76 to 0.84) \cite{hynninen2009stability}. The other two Laves phases show essentially the same distributions, as shown in the SM \cite{SM}. Similarly, for the metastable AlB$_2$ phase, we find an effective size ratio $\bar\sigma_{\mathrm{B}}/\bar\sigma_{\mathrm{Al}} \simeq 0.54$ that is consistent with the binary hard sphere equivalent \cite{eldridge1995binary, eldridge1993entropy}, as shown in the SM \cite{SM}.

The size distribution inside the $\mathrm{ico\text{-}NaZn}_{13}$ crystal is shown in Fig. \ref{fig:freezingline}e. In this case, we see three distinct peaks: one for the larger Na sites, one for the Zn particles that form an icosahedral shell, and a final one for the central Zn site within that shell, which tends to be slightly smaller than the shell particles. This reduction in size of the center Zn-particle was suggested as an alternative to the binary form of the $\mathrm{ico\text{-}NaZn}_{13}$ phase based on space-filling principle calculations in 1980 \cite{murray1980close}. Specifically, Murray and Sanders showed that with a smaller central Zn particle, the maximum packing possible for the NaZn$_{13}$ phase is higher than in a purely binary mixture. In this polydisperse mixture, particles have the freedom to split into three populations and benefit from this more efficient packing. Overall, the average size ratio between Na- and Zn-particles ($\bar\sigma_{\mathrm{Zn}}/\bar\sigma_{\mathrm{Na}} \simeq 0.57$) is again consistent with the size ratio regime where NaZn$_{13}$ is found in binary hard-sphere studies (0.54 to 0.625) \cite{eldridge1995binary, eldridge1993entropy}.

The size distribution inside the metastable oS276 crystal is shown in Fig. \ref{fig:freezingline}f. Here, the total number of local particle environments is very large, due to the complexity of the unit cell. Empirically, however, we find that the particle sizes can be divided into five groups with distinct size distributions, each corresponding to different sets of lattice sites in the crystal. All the mentioned size ratios are slightly dependent on the polydispersity of the fluid, as shown in the SM \cite{SM}.

Finally, to examine the behavior of the crystal size distribution at different polydispersities, we plot in Fig. \ref{fig:freezingline}g the mean particle size (split out based on lattice site) as a function of fluid polydispersity. For clarity, we only show the phases that we have determined can stably coexist with the fluid. Consistently across all crystals, we observe that the mean particle sizes increase with increasing polydispersity. This is consistent with the idea that fractionation preferentially selects the larger particle sizes that are available to form the crystal. The extreme sizes of the large particles in the ico-NaZn$_{13}$ phase fall outside of the range of particle sizes we studied in the EDMD simulations to determine the $\delta\mu(\sigma)$ function. To account for this, we confirmed that the extrapolation of $\delta\mu(\sigma)$ was accurate by testing the surface forces on these extremely large particles, as discussed in the SM \cite{SM}. That said, the extreme size of the large particles in the NaZn$_{13}$ phase strongly suggests that the stability of this phase will be extremely sensitive to the tails of the particle size distribution. Hence, small changes to the exact distribution function could easily destabilize this phase in favor of another. 

Our observations come with a few caveats. First, we have explicitly limited ourselves here to exploring the freezing line of a fluid with a fixed size distribution. In other words, we look for the crystal that would come out of a very large fluid, in the limit where the crystallite is sufficiently small to avoid affecting the overall size distribution. At densities beyond the freezing line, additional crystal phases, as well as coexistences of multiple crystal phases, are expected to appear \cite{fasolo2004fractionation}. Second, similar to most simulation studies of phase behavior, our methodology relies on knowing the relevant candidate crystal structures in order to predict their stability. Any crystal structure we did not consider could in principle still be a stable crystal phase. Here, we have tried to minimize this risk with a careful selection of candidate phases, but we cannot exclude the possibility of having missed a phase, especially at high polydispersities. Finally, we note that there is a distinction between the equilibrium phase diagram and the kinetics of self-assembly. It may very well be difficult to spontaneously form these phases out of a homogeneous fluid, especially in cases where the crystal demands particles that are rare in the pure fluid phase. That said, the observation of polydisperse nanoparticles (albeit charged) forming complex phases in experiments \cite{cabane2016hiding, moretti2023gold} and many of these phases appearing in simulations with accelerated dynamics \cite{bommineni2019complex, coslovich2018local, lindquist2018communication} support the possibility of seeing these phases in real systems.

In conclusion, we determined the freezing line of polydisperse hard-sphere fluids with a Gaussian size distribution, taking into account the possibility of complex crystal phases. Our results show that polydispersity is not always a hindrance to crystallization, but can also open up new routes towards complex ordered equilibrium structures.

\textit{Acknowledgements}---L.F. and L.M. acknowledge funding from the Dutch Research Council (NWO) under the grant with project number VI.C.242.116 which is financed by the Dutch Research Council (NWO). F.S. acknowledges funding from the Agence Nationale de la Recherche (ANR), grant ANR-21-CE30-0051.

\bibliography{references}

\end{document}